\documentclass[preprint,12pt]{elsarticle}
\usepackage{tostada-style}

\journal{Computer Physics Communications}

\begin{document}

\begin{frontmatter}

\title{\tostada: a unified toolkit for generating and characterising
correlated disordered media}

\author[mlu,izm]{Prerak Dhawan\corref{cor1}}
\ead{prerak.dhawan@physik.uni-halle.de}

\author[izm]{Elias Mende}
\author[mlu,izm]{Alexander Sprafke}
\cortext[cor1]{Corresponding author}

\affiliation[mlu]{organization={Institute of Physics, Martin Luther University Halle-Wittenberg, 06120 Halle (Saale), Germany}}

\affiliation[izm]{organization={Interdisciplinary Center for Materials Science, Martin Luther University Halle-Wittenberg, 06120 Halle (Saale), Germany}}

\begin{abstract}

Correlated disorder, ranging from stealthy hyperuniform point patterns to spinodal and phase-field morphologies, is produced by a variety of routes, such as geometric constructions, equilibrium sampling under a pair potential, inverse optimisation against reciprocal space features, and the
integration of free-energy dynamics. However, these routes have little in common with each other. Each route usually comes
with its own code and its own way of measuring the result, which makes structures from different routes hard to compare. We present \tostada{}
(TOolkit for Spatially TAilored Disordered Arrangements), an open-source Python package that places four distinct routes behind two shared representations, point distributions and two-phase fields, and a single characterisation layer. Generators are organised by what the user prescribes, i.e., a geometric rule, an interaction, a target statistic or a dynamics. Point patterns can be converted to two-phase fields, and two-dimensional fields made of discrete features back to point patterns, so that structures of either origin are measured with the same descriptors, including the structure factor $\Sqv$, the spectral density $\chiVqv$, the hyperuniformity index, number and volume-fraction variances, Minkowski functionals and, in two dimensions, Minkowski structure metrics. 
We verify one generator per route against an exact result, in two and three dimensions, and use the common characterisation layer to compare structures from all four routes.

\end{abstract}



\end{frontmatter}

\section{Introduction}
\label{sec:intro}
Heterogeneous materials with correlated spatial disorder, i.e. neither periodic nor uncorrelated (random), allows one to tailor how a material scatters waves and carries mechanical load through its statistical microstructure~\cite{torquato2002book,torquato2018}. In photonics, correlated disorder sets the optical response of scattering
media~\cite{vynck2023,lalanneDisorderedOpticalMetasurfaces2025}: stealthy hyperuniform networks support isotropic band gaps~\cite{florescu2009} and waveguides with freeform bends~\cite{man2013,milosevic2019}, and disordered nanostructures with tailored correlations trap light and reduce reflection in thin and planar solar cells~\cite{vynck2012,dhawan2024anti,lambertzIntegratingHyperuniformDisorderedLight2026,massiot2020progress} and enhance light extraction in OLEDs~\cite{piechullaCorrelatedDisorderSubstrateIntegrated2023}. In nature, interconnected chitin networks only \SIrange{5}{15}{\micro\metre} thick reflect more than 70\% of the incident light through multiple scattering~\cite{burresi2014bright}. The same ideas carry over to sound and elastic waves, where stealthy arrangements of scatterers suppress acoustic scattering~\cite{romerogarcia2019} and hyperuniform 
phononic structures open wide band gaps~\cite{gkantzounis2017}, and to mechanics,  
where spinodal-like architectures give tunable, defect-tolerant stiffness~\cite{kumar2020}. Correlated porous microstructures likewise control transport and mechanical response in ways that neither ordered nor uncorrelated pore networks reproduce~\cite{torquato2002book}. Porous glasses are a long-standing example, where the interconnected pore network is set by spinodal decomposition of a phase-separating melt and is well described by excursion sets of Gaussian random fields~\cite{neumann2024morphology}.

The difficulty in working with this class of materials arises from the number and diversity of the available methods rather than from their absence. The same target, for instance a medium whose long-wavelength density fluctuations are suppressed, can be reached by geometric
constructions such as perturbed lattices and Lloyd relaxation~\cite{du1999centroidal}; by equilibrium sampling under a soft repulsive
potential; by optimising particle positions against a prescribed
reciprocal space spectrum~\cite{uche2004,wang2024designer}; or by integrating
phase-field dynamics such as Cahn--Hilliard
coarsening~\cite{cahn1958} or the phase-field crystal
model~\cite{elder2004}, which have recently been used to generate
disordered hyperuniform patterns directly from a free
energy~\cite{mamaev2026free}. 
These routes come from different communities, and each of them have developed their own codes, representation (particle coordinates or voxel
fields) and conventions for measuring the result. Therefore, a structure
obtained by one route cannot easily be compared with a structure obtained by another, even when both are meant to realise the same statistics.

Open tools address parts of this problem. MCRpy~\cite{seibert2022mcrpy}
casts microstructure reconstruction as a modular optimisation over
descriptors of voxel images; PoreSpy~\cite{gostick2019porespy} provides
image-based analysis of porous media; and the \code{structure\_factor}
toolbox~\cite{hawat2023structurefactor} provides estimators of the
structure factor and statistical tests of hyperuniformity for point
processes. \code{freud}~\cite{ramasubramani2020freud} computes structure factors and local order parameters of particle configurations, and Minkowski tensor methods~\cite{schroederturk2013minkowski} quantify the morphology and anisotropy of cellular and two-phase structures; stochastic reconstruction of two-phase media from prescribed correlation functions goes back to Yeong and Torquato~\cite{yeong1998reconstructing}. 
However, to the best of our knowledge, point patterns and two-phase fields, forward and inverse generation, and a common set of real-space and reciprocal-space descriptors have not yet been integrated in a single package, which would be desirable for the tailored disorder community.

This paper introduces \tostada{} (TOolkit for Spatially TAilored Disordered Arrangements), a Python package built on a simple premise.
Generators may differ in what they prescribe, but every structure they
produce should land in the same representation and should be measured in
the same way. Concretely, \tostada{} provides
\begin{enumerate}
  \item two shared representations, point distributions and two-phase
        fields, with explicit conversions between them
        (\cref{sec:design});
  \item generators for four classes of correlated disorder, organised by
        what is prescribed: a geometric rule, an interaction, a target
        statistic or a dynamics (\cref{sec:generators,tab:generators});
  \item one characterisation layer of reciprocal-space, real-space and
        morphological descriptors that applies to every structure
        regardless of its origin (\cref{sec:characterisation,tab:descriptors}).
\end{enumerate}
\begin{figure}
    \centering
    \includegraphics[width=1\linewidth]{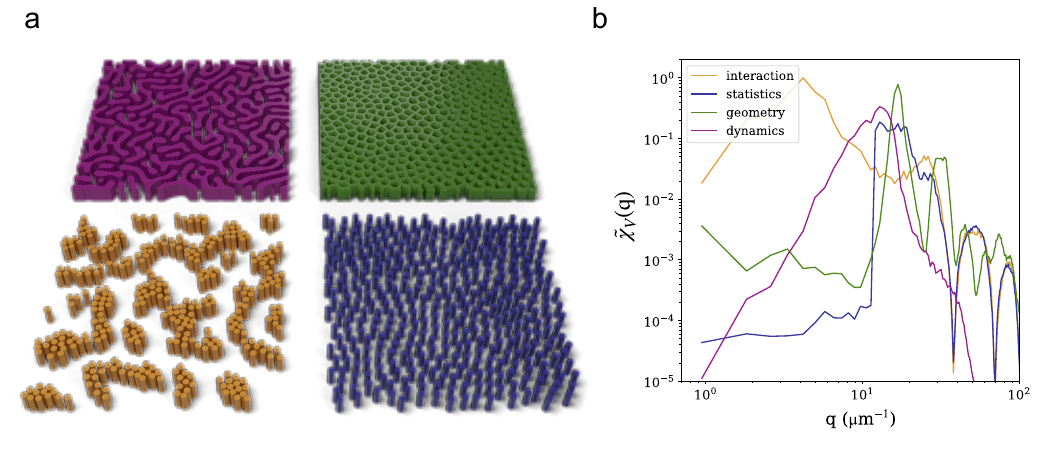}
    \caption{Correlated disorder from four generation routes, compared on one footing. (a) exemplary structures colored by what the user prescribes: geometry (Voronoi network of a Poisson distribution relaxed after $N=150$ Lloyd iterations, green), 
    interaction (represented by Metropolis Monte Carlo with a square-well attraction potential, orange), statistic
  (represented by stealthy hyperuniform point pattern, blue) and dynamics (Cahn--Hilliard after an off-critical quench, violet). All are two-phase fields in the same periodic box of side \SI{8}{\micro\metre}, so their spectra are sampled at the same wavevectors, while their characteristic lengths differ; point patterns are decorated with disks and rasterised with periodic boundaries. (b)~Angularly averaged spectral densities on logarithmic axes, normalised by the highest peak among the four.} 
    \label{fig:placeholder}
\end{figure}

\Cref{fig:placeholder} illustrates this idea. Four structures generated by
four different routes are converted to two-phase fields and measured with the
same descriptor, the spectral density $\chiVq$. All four are generated in the
same periodic box of side $L=\SI{8}{\micro\metre}$, so that their spectral
densities are sampled on the same reciprocal lattice
$\qv\in(2\pi/L)\mathbb{Z}^2$ and share the same lowest accessible wavevector
$q_{\min}=2\pi/L$. Their angular averages can therefore be compared directly,
without any rescaling or interpolation, even though their characteristic
lengths differ.

The clustered system carries its weight at small $q$, on the scale of its clusters, whereas the Voronoi network and the stealthy disks peak at the cell and particle spacing, the latter with a sharp drop below the stealthy cutoff. In contrast, the conserved Cahn--Hilliard dynamics suppresses long-wavelength fluctuations most strongly.
These differences should not be read as a fingerprint of the generation route
itself. They also reflect the choices made within each route, such as the
square-well attraction of the Monte Carlo run and the decoration of the point
patterns with discs or with Voronoi struts, the latter entering $\chiVq$
through the form factor of the inclusion (\cref{sec:characterisation}).

Therefore, the figure does not classify the generation routes. Instead, it demonstrates that structures of different origin, and of different native representation, can be brought onto a common quantitative footing. The same structures can be passed to every other descriptor of \cref{tab:descriptors}. 
Because the characterisation layer accepts any segmented image, it applies equally to experimentally obtained micrographs and tomograms of fabricated samples for analysis of structural features as well as for construction of their digital twins.

\tostada{} also contains interfaces to physics solvers, including export of geometries to finite-difference time-domain electromagnetic simulations and a lattice-particle solver for the mechanics of two-phase media. Coupling generated structures to physical response is a separate problem and is not discussed here; this paper is confined to generation and characterisation of correlated disorder media.

\section{Design}
\label{sec:design}

\subsection{Two representations}

A \code{PointDistribution} holds $N$ positions $\{\rv_j\}$ in a box of
side lengths $L_x, L_y\,(,L_z)$ in two or three dimensions, a particle
diameter used when the points are decorated, and optional per-point
weights for marked point distributions~\cite{torquato2026hyperuniformity}. A \code{PhaseDistribution} holds a scalar field $I(\rv)$ on a
regular grid of pixel or voxel size $\Delta x$, with values between
0 and 1; a binary field is the indicator function of one phase of a
two-phase medium. Lengths are in micrometres and wavenumbers in
\si{\per\micro\metre} throughout the package.

Both classes expose the same reciprocal-space and real-space interface: a call to \code{ReciprocalSpace()} returns the full $\Sqv$ or $\chiVqv$ on the reciprocal lattice of the box together with its angular average, \code{RealSpaceCorrelations()} returns the full $\Gtwo(\rv)$ or $\chi_V(\rv)$ with its angular average, and
\code{Hyperuniformity\_data()} and \code{translational\_order\_metric()}
are available on both. Generators return one of the two classes, so any
generated structure can be passed to any descriptor without conversion
code written by the user.

\subsection{Converting between the two representations} 
\label{sec:point2phase}

A point pattern becomes a two-phase medium by decorating each point with
an inclusion (\code{Phaseobject}): disks (in 2D) or spheres (in 3D) by default, or
squares, diamonds and regular polygons, or an arbitrary user-supplied
footprint. Alternatively, the Voronoi tessellation of a point pattern can be
dilated into a strut network (\code{Phaseobject\_voronoi}), optionally
after Lloyd relaxation (\code{Phaseobject\_CVT} or \code{relax\_points}), or the Delaunay triangulation can be used (\code{Phaseobject\_delaunay}). Points can
also serve as nucleation sites or initial conditions for the field
generators of \cref{sec:gen-dynamics}.

The conversion must respect the boundary conditions of the point pattern.
For a periodic pattern, inclusions that straddle the box edge have to be
wrapped; discarding them leaves a depleted band around the cell that acts
as a long-wavelength density fluctuation and modifies spatial correlations. Therefore, \tostada{} performs the periodic decoration with \code{mode='periodic'} in 2D/3D.

The conversion also runs in the opposite direction. The \code{Morphology}
class detects the discrete features of a two-phase field above an iso-level
and returns their centroids, which can be exported directly as a
\code{PointDistribution} and then measured with the point descriptors of
\cref{sec:characterisation}. \Cref{sec:structure_metrics} uses this route to
compare the local symmetry of fields and of point patterns in the same way.
However, this direction is restricted to two-dimensional fields that are made
of discrete features. It does not apply to bicontinuous morphologies such as
spinodal structures, for which the global Minkowski functionals are reported
instead.

\subsection{Implementation}

Array operations use NumPy~\cite{harris2020numpy} and
SciPy~\cite{virtanen2020scipy}; reciprocal-space sums and the
optimisers of \cref{sec:gen-statistic} use GPU/CPU version of JAX~\cite{jax2018}, and the
phase-field integrator and the lattice-heavy routines use CuPy when a
CUDA device is present. Every GPU path falls back to a CPU
implementation that gives the same results to floating-point precision,   
so the package installs and runs
on machines without a GPU. Modules are labelled stable, beta or
experimental in the repository.

\section{Generating correlated disorder}
\label{sec:generators}

\Cref{tab:generators} organises the generators by what the user
prescribes. It separates methods by their inputs rather than their algorithms, and it
makes explicit that structures from different rows can be compared only
through a common set of outputs (\cref{sec:characterisation}).
\begin{table}[!t]
\centering
\caption{Generators in \tostada{}, grouped by what is prescribed. P:
point distribution; F: two-phase field.}
\label{tab:generators}
\footnotesize
\begin{tabularx}{\textwidth}{@{}l >{\raggedright\arraybackslash}p{0.22\textwidth} R c c@{}}
\toprule
Prescribed & Generator & Entry point & Output & Dim. \\
\midrule
\multirow{7}{*}{\textcolor{clsgeometry}{\textbf{geometry}}}
 & Poisson process & \code{Pointprocess.poisson}, \code{Phaseprocess.poisson} & P, F & 2D/3D \\
 & Perturbed lattices & \code{Pointprocess.rect\_lattice}, \code{hex\_lattice} & P & 2D/3D \\
 & Random sequential adsorption & \code{Pointprocess.RandomSequentialAdsorption} & P & 2D/3D \\
 & Hyperplane intersection process & \code{Pointprocess.hyperplane\_intersection} & P & 2D \\
 & Gaussian random fields, band-pass fields & \code{Phaseprocess.GRF\_microstructure}, \code{bandpass\_microstructure} & F & 2D/3D \\
 & Boolean models & \code{Phaseprocess.boolean\_discs}, \code{boolean\_spheres} & F & 2D/3D \\
 & Plane-wave (quasi)crystals & \code{Phaseprocess.mode\_expansion\_microstructure} & F & 2D \\
\midrule
\textcolor{clsinteraction}{\textbf{interaction}}
 & NVT Metropolis Monte Carlo with custom pair potentials & \code{MonteCarlo}, \code{Pointprocess.metropolis} & P & 2D/3D \\
\midrule
\multirow{3}{*}{\textcolor{clsstatistic}{\textbf{statistic}}}
 & Target structure factor (stealthy, tabulated arrays) & \code{Optimization}, \code{Pointprocess.reciprocal\_space\_optimization} & P & 2D \\
 & Analytic $\Sq$ targets & \code{Pointprocess.ginibre}, \code{fourier\_dual\_ocp}, \code{hermite\_gaussian}, \code{anti\_hyperuniform} & P & 2D \\
 & Target spectral density & \code{Optimization\_phase} & F & 2D/3D \\
\midrule
\textcolor{clsdynamics}{\textbf{dynamics}}
 & Cahn--Hilliard, Swift--Hohenberg, damped Kuramoto--Sivashinsky, phase-field crystal (hex, square) with custom correlation kernels & \code{physics.PhaseField} & F & 2D/3D \\
\bottomrule
\end{tabularx}
\end{table}

\subsection{Prescribed geometry}
\label{sec:gen-geometry}

Geometric generators specify the structure through a construction rule.
Perturbed square and hexagonal lattices displace each site by uniform
noise, which for the square lattice may be spatially correlated with a
Gaussian correlation length; in three dimensions the hexagonal generator
offers ABA, AAA and ABC stackings. A sequential deposition generator
places particles one at a time and accepts each with a probability that
depends on its distance to the particles already placed, through a
half-Gaussian of tunable width centred on the target spacing~\cite{piechulla2018fabrication}. It
therefore produces more ordered patterns than classical random sequential
adsorption with a hard exclusion radius, and can deposit onto a substrate
given as a two-phase field. Another method to get ordering via this route is through \code{relax\_points}
which performs a Lloyd relaxation of the voronoi centroids of any point distribution~\cite{du1999centroidal}.
The hyperplane intersection process places points at the intersections of random lines
and is anti-hyperuniform, $\Sq\to\infty$ as $q\to0$~\cite{torquato2018}. 

On the field side, excursion sets of Gaussian random fields are obtained by thresholding a
correlated Gaussian field at the level that gives the requested volume fraction, with covariance functions selected from a library of analytic forms~\cite{torquato2002book,neumann2024morphology}.
Additionally, band-pass fields retain only the Fourier modes in an annulus
around a chosen wavenumber, and Boolean models of overlapping disks or
spheres have closed-form statistics and therefore serve as validation
cases. Furthermore, plane-wave expansions over the shells of a crystal or quasicrystal
produce hexagonal, square, decagonal or dodecagonal patterns, optionally
confined to a seed region.
These patterns need not be ordered. Each Bragg peak of the expansion can be
broadened into a Gaussian blob of a chosen width in $q$ with random phases
(\code{spread}), which removes the translational order while retaining the
$n$-fold orientational order, so that the result is a disordered field with
$n$-fold statistics. The field is continuous in either case and can be
thresholded at the quantile that gives the requested volume fraction
(\code{binarize}), in the same way as the excursion sets above.

\subsection{Prescribed interaction} 
\label{sec:gen-interaction}

The \code{MonteCarlo} class samples the canonical ensemble of $N$
particles interacting through an isotropic pair potential $u(r)$ and an
optional external field. Every particle is displaced one at a time by a
random amount of at most $\delta$, and the move is accepted with probability
$\min[1,\exp(-\Delta U/k_BT)]$, where $\Delta U$ is the change in potential
energy that it causes, so that the sampled configurations follow the Boltzmann distribution~\cite{torquato2002book}. Since $\delta$ sets how
many moves are accepted, it is adjusted during the first part of the run
until a target acceptance rate is reached and then held fixed, because
adjusting it further would make it depend on the configurations already
visited and spoil the Boltzmann sampling.

Periodicity can be switched off along $z$ to model slabs and confined
monolayers. Any callable $u(r)$ is accepted, and the package provides
inverse-power-law, Weeks--Chandler--Andersen, Hertzian, Lennard-Jones,
square-well and hard-core Yukawa potentials, together with a
\code{tabulated\_potential} that turns numerical data, for instance a
potential inverted from a measured pair correlation function, into a
callable $u(r)$.
This route is the forward counterpart of
\cref{sec:gen-statistic}, i.e., the interaction is prescribed and the
structure is whatever that interaction produces at temperature $T$.

\subsection{Prescribed statistic}
\label{sec:gen-statistic}
\begin{figure}
  \centering
  \includegraphics[width=0.85\textwidth]{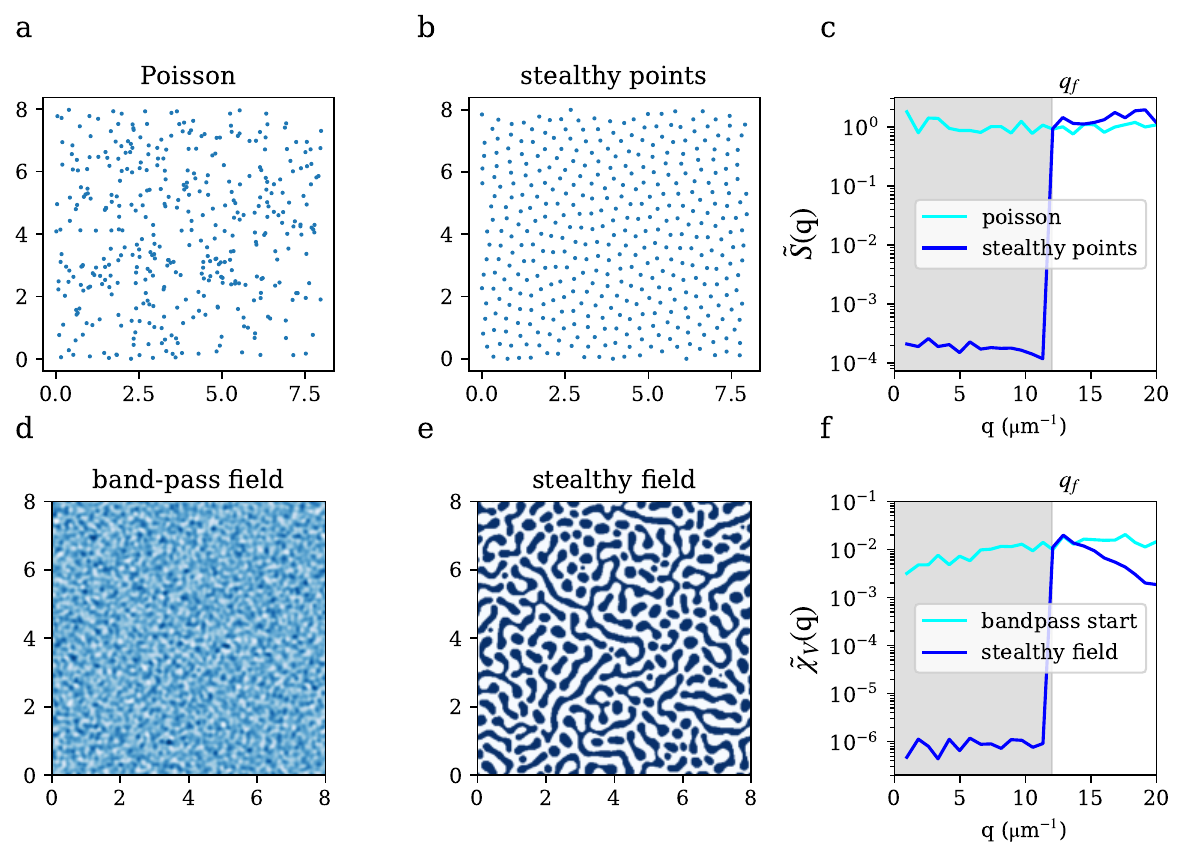}
  \caption{Prescribed statistics demonstrated in 2D. (a)~Poisson pattern of $N=400$ points used
  as the starting configuration and (b)~the stealthy pattern obtained by minimising 
  Eq.~\ref{eq:obj-points} with $S_t=0$ for $0<q\le \SI{12}{\micro\metre}^{-1}$ and $D_0=0.5a$, where $a$ is the mean interparticle distance.
  (c)~$\Sq$ before (cyan) and after (blue); (d)~Bandpass random field used as the start, generated with a wide annulus $\Delta q$ so that the start is still disordered;
  (e)~the two-phase field obtained by minimising Eq.~\ref{eq:obj-field} with a
  stealthy target ${\chi_V}_t=0$ for $0<q\le \SI{12}{\micro\metre}^{-1}$ at $\varphi=0.5$.
  (f)~$\chiVq$ before and after. The shaded band represents the
  constrained region.
  }
  \label{fig:inverse}
\end{figure}
\paragraph{Point patterns} The \code{Optimization} class moves particles
to match a target structure factor $S_t(\qv)$, defined in Eq.~\ref{eq:Sq}, generalising the
collective-coordinate approach~\cite{uche2004,dhawan2023reliability}. This paper focuses on the optimization of un-weighted distributions and therefore does not discuss the optimization scheme with weights also as a degree of freedom. The objective combines a misfit, with respect to a target, over a region of interest
$\mathcal{K}$ in reciprocal space with a real-space overlap penalty,
\begin{equation}
  \Phi(\{\rv_j\}) =
  \frac{\sum_{\qv\in\mathcal{K}} W(\qv)\,[\Sqv-S_t(\qv)]^2}{\sum_{\qv\in\mathcal{K}} W(\qv)}
  + \lambda_g\,\frac{1}{N}\sum_{i<j} g\!\left(r_{ij}\right),
  \label{eq:obj-points}
\end{equation}
where $g(r)$ is a linear or Gaussian penalty that is non-zero only for
pair distances $r_{ij}<D_0$ under the minimum-image convention. Setting
$S_t=0$ on $0<|\qv|\le q_f$ yields stealthy hyperuniform patterns, whose
degree of stealthiness is set by the ratio of constrained to total degrees
of freedom $\chi$~\cite{uche2004}; a helper function \code{Q\_from\_chi} accessible in both points and phases, converts $\chi$ to the cutoff
$q_f$. The target may also be a measured or tabulated $\Sq$, or one of the
analytic forms of~\cite{wang2024designer}: the Ginibre ensemble
($\Sq=1-\e^{-(aq)^2/4\pi}$, class~I hyperuniform), its Fourier dual
($\Sq=1-\e^{-aq/\pi}$, class~II), a Hermite--Gaussian form
(non-hyperuniform) and an anti-hyperuniform form ($\Sq=1+1/aq$). 
These generators produce point patterns whose structure factor matches the
analytic target over the constrained region $\mathcal{K}$ alone, and is left free outside it. 
However, they do not sample the underlying ensembles. 
The gradient of Eq.~\ref{eq:obj-points} is evaluated analytically in chunks over
$\qv$ and passed to L-BFGS-B~\cite{liu1989lbfgs}; a subset of particles
can be held fixed while still contributing to $\Sqv$.

\paragraph{Two-phase fields} 
\code{Optimization\_phase} treats the field as a density in the manner of topology optimisation~\cite{bendsoe2004topology}. 
The design variable $\rho(\rv)\in[0,1]$ is smoothed by an optional Gaussian density filter $\mathcal{F}$ that sets a minimum feature size, then projected towards a binary field with the smoothed Heaviside projection ~\cite{wang2011projection,sigmund2007morphology},
\begin{equation}
  I = P_\beta(\mathcal{F}\rho), \qquad
  P_\beta(x)=\frac{\tanh(\beta x_0)+\tanh[\beta(x-x_0)]}{\tanh(\beta x_0)+\tanh[\beta(1-x_0)]},
\end{equation}
and the objective
\begin{equation}
  \Phi(\rho) =
  \frac{\sum_{\qv} W(\qv)\,[\chiVqv-\chi_t(\qv)]^2}{\sum_{\qv}W(\qv)\,[\varphi(1-\varphi)]^2}
  + \lambda_V\,\bigl(\langle I\rangle-\varphi\bigr)^2
  + \gamma\,\bigl\langle 4I(1-I)\bigr\rangle
  \label{eq:obj-field}
\end{equation}
is minimised with L-BFGS-B, with the gradient obtained by automatic
differentiation in JAX CPU/GPU. 
The first term plays the role of the Fourier-space energy that is similar to reaching a target spectral density by stochastic pixel swaps~\cite{chen2018}. Here, the same target is reached by gradients through the filter and the projection.

The first term matches the target spectral
density, normalised so that its scale does not depend on the volume
fraction $\varphi$, while the second term enforces the volume fraction and
the third term penalises intermediate grey values. The projection sharpness $\beta$ is
raised in stages, so the field approaches a binary medium as the
optimisation proceeds. Weight functions for stealthy, band-limited and soft-tapered targets are provided. For \cref{fig:inverse}, $\beta$ is doubled from 1 to 500 over successive stages while $\gamma$ grows geometrically from 0.01 to 0.05, with $\lambda_V=10$.

\subsection{Prescribed dynamics}
\label{sec:gen-dynamics}
The \code{PhaseField} class integrates the dynamics of an order
parameter $\psi(\rv,t)$. For a free-energy functional $F[\psi]$ with
$\mu=\delta F/\delta\psi$, the evolution is either conserved or
non-conserved,
\begin{equation}
  \partial_t\psi = D\,\nabla^2\mu \quad\text{(conserved)}, \qquad
  \partial_t\psi = -D\,\mu \quad\text{(non-conserved)}.
  \label{eq:pf}
\end{equation}
Conserved dynamics, which keep $\langle\psi\rangle$ fixed, cover
Cahn--Hilliard~\cite{cahn1958} for spinodal decomposition and coarsening,
the phase-field crystal model~\cite{elder2004} with hexagonal and square variants, and the structural phase-field
crystal (XPFC)~\cite{greenwood2010free} with a user-supplied correlation kernel.
The Swift--Hohenberg model~\cite{swift1977} is integrated with non-conserved
dynamics. Like the phase-field crystal, it selects a preferred wavenumber
$q_0$, but $\langle\psi\rangle$ is free to change. The damped Kuramoto--Sivashinsky equation~\cite{paniconi1997damped},
\begin{equation}
  \partial_t\psi = -\alpha\psi - \nu\nabla^2\psi - \kappa\nabla^4\psi
  + \tfrac{\lambda}{2}|\nabla\psi|^2,
\end{equation}
is also non-conserved and has no free energy. Additional terms can be
added to the chemical potential by passing a function.

A conserved Gaussian white noise $\nabla^2\eta$ of tunable amplitude can also
be added to the right-hand side of any of these models, which represents
substrate fluctuations and sweeps the resulting morphologies from ordered to
quasi-ordered and disordered hyperuniform~\cite{mkhonta2024liquid}. 
Equation~\ref{eq:pf}
is integrated either by explicit Euler steps or by a semi-implicit
spectral scheme in which the stiff linear part $\hat L(q)$ is treated
implicitly and the nonlinear part $\hat N$ explicitly,
\begin{equation}
  \hat\psi^{\,n+1}(\qv) =
  \frac{\hat\psi^{\,n}(\qv) - \Delta t\,D\,M(q)\,\hat N^{\,n}(\qv)}{1+\Delta t\,D\,M(q)\,\hat L(q)},
\end{equation}
where, $M(q)=1$ for non-conserved and $q^2$ for conserved dynamics. The final state is returned as a \code{PhaseDistribution}; a threshold yields a two-phase medium at a chosen volume fraction.

\begin{figure}[!htbp]
  \centering
  \includegraphics[width=\textwidth]{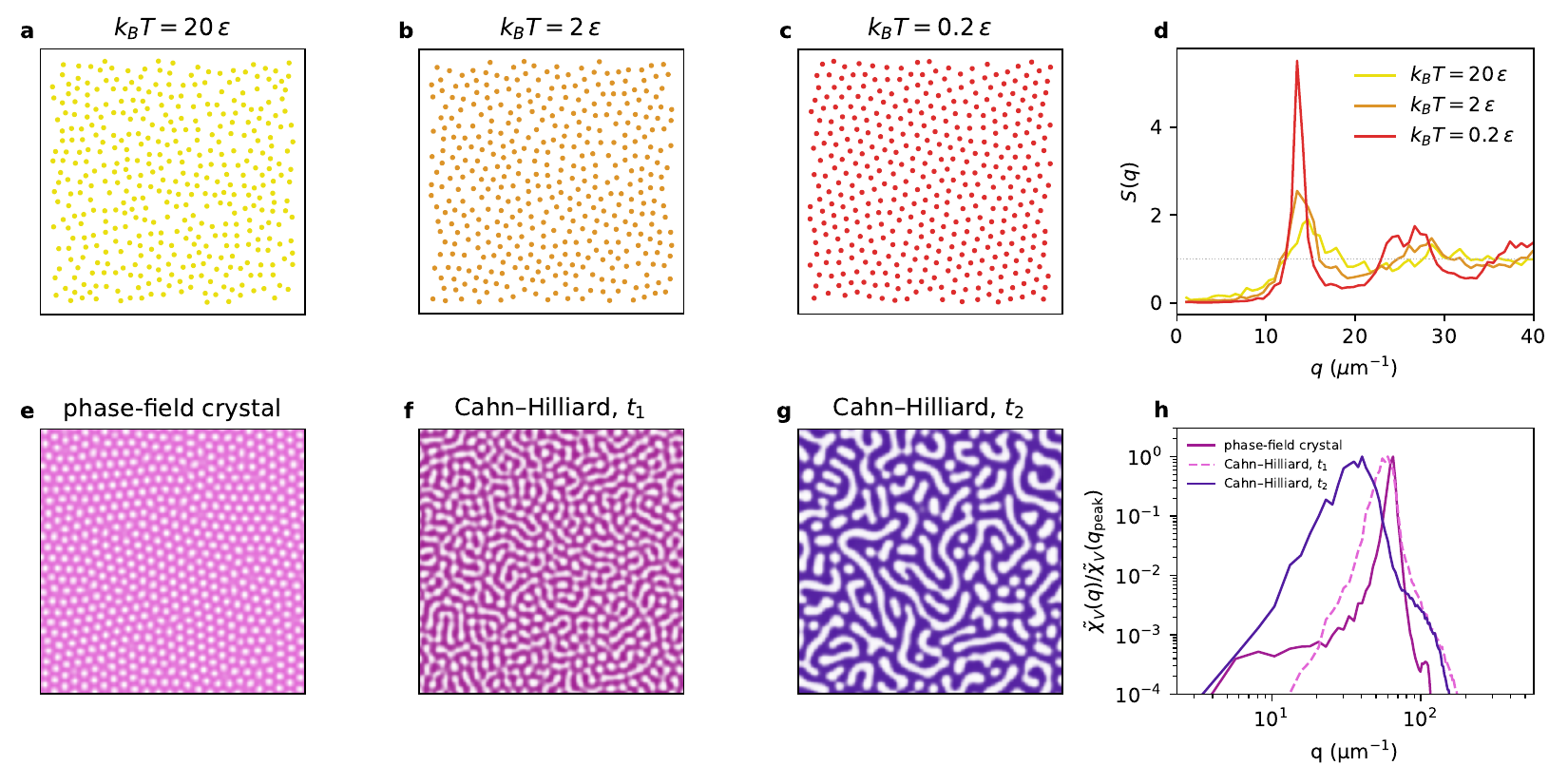}
  \caption{Prescribed interaction and prescribed dynamics. (a--c)~Metropolis
  Monte Carlo of $N=400$ particles with a Weeks--Chandler--Andersen
  potential ($\sigma=\SI{0.45}{\micro\metre}$) at three temperatures, from
  a dense fluid to a strongly ordered state, and (d)~their $\Sq$. (e)~A
  phase-field crystal (hexagonal) and (f,g)~a Cahn--Hilliard field at two
  times; (h)~their spectral densities, where coarsening shifts the
  Cahn--Hilliard peak to lower $q$.}
  \label{fig:forward}
\end{figure}

\Cref{lst:api} shows a typical workflow of the interface demonstrating all the four structure classes discussed in Sec.~\ref{sec:generators}.
The field descriptors do not require a binary field: Eq.~\ref{eq:chiV} applies    
equally to a grey-scale field, with $\varphi$ its mean, so the phase-field      
crystal in \cref{lst:api} is measured without thresholding.
Using such a class-based representation, more complex workflows also become possible. For example, a pattern produced by one route can be measured with the descriptors of \cref{sec:characterisation}, and that measurement, or a descriptor extracted from an experimental image, can then serve as the target of another route. This is how a large random sequential adsorption pattern yields a small periodic cell that carries its two-point statistics and is tractable for electromagnetic simulation~\cite{dhawan2023reliability}, a chain
that the notebook \code{point\_distribution\_optimization} reproduces.                     

\begin{lstlisting}[float=t,caption={Four generation routes and a single measurement call. Lengths in \si{\micro\metre}.},label={lst:api}]
import numpy as np, tostada as tost
from tostada import Statistics as stats
from tostada.physics.phase_field_dynamics import PhaseField

characteristic_length = 0.2 # microns
pp = tost.Pointprocess(BoxSize=4, diameter=characteristic_length/2, ax=characteristic_length)  
pts = pp.poisson()
pts.relax_points()                            # geometry
mc  = pp.metropolis(potential=stats.wca_potential, kT=2,       # interaction
                    r_cut=0.8, potential_kwargs=dict(eps=1.0, sigma=0.45),n_sweeps=1000) 

stealthy = pp.reciprocal_space_optimization(target=None,Qmax=100,q_f = pts.Q_from_chi(0.4)) # statistics

pf = PhaseField(model="pfc_hex", N=300, p=-0.3, dt=0.0001,
                num_iter=1000, resolution=0.01, scheme="semi_implicit")       # dynamics
pf.solve(r=-0.5, q0=2*np.pi/characteristic_length)

for s in (pts, mc, stealthy, pf.final_state):
    fwhm, H = s.Hyperuniformity_data()[:2]      # same descriptor for all
\end{lstlisting}

\section{Characterisation}
\label{sec:characterisation}

\Cref{tab:descriptors} lists the descriptors, each of which applies to the
representation shown in the table. A structure can also be measured with the
descriptors of the other representation whenever it can be converted
(\cref{sec:point2phase}), which is always possible from points to fields and,
in two dimensions, from fields with discrete features back to points.

\begin{table}[!htbp]
\centering
\caption{Descriptors in \tostada{}. P: point distribution; F: two-phase field.}
\label{tab:descriptors}
\small
\begin{tabularx}{\textwidth}{@{}>{\raggedright\arraybackslash}p{0.25\textwidth} c >{\raggedright\arraybackslash}p{0.13\textwidth} R@{}}
\toprule
Descriptor & Symbol & Applies to & Measures \\
\midrule
Structure factor & $\Sqv$, $\Sq$ & P & pair correlations in reciprocal space, Eq.~\ref{eq:Sq} \\
Spectral density & $\chiVqv$, $\chiVq$ & F & reciprocal-space correlations of a two-phase medium, Eq.~\ref{eq:chiV} \\
Two-point correlation function & $\Gtwo(\rv)$ & P & direction-resolved pair correlations \\
Autocovariance & $\chi_V(\rv)$ & F & real-space two-point statistics \\
Number variance & $\sigN(R)$ & P & density fluctuations in a window of radius $R$ \\
Volume-fraction variance & $\sigV(R)$ & F & phase-fraction fluctuations in a window \\
Hyperuniformity index, exponent & $\HU$, $\alpha$ & P, F & suppression of long-wavelength fluctuations, Eq.~\ref{eq:H} \\
Peak position and width & $\qpk$, $\Delta q$ & P, F & characteristic length and its sharpness \\
Translational order metric & $\tau$ & P, F & deviation from uncorrelated two-point statistics, Eq.~\ref{eq:tau} \\
Spherical contact distribution & $\Hs(\text{r})$ & F & pore-size distribution \\
Lineal-path function, chord lengths & $L(\text{r})$, $\ell$ & F & linear connectivity, anisotropy \\
Percolation & -- & F & cluster count, largest cluster, spanning \\
Minkowski functionals & $A$, $P$, $\chi_E$ & F & area, interface length, Euler characteristic \\
Minkowski structure metrics & $\psi_s$ & F (2D) & local $s$-fold symmetry of objects or pores \\
\bottomrule
\end{tabularx}
\end{table}

\subsection{Reciprocal space}

For a point distribution of $N$ points $\{\rv_j\}$ carrying weights $w_j$, the
structure factor is
\begin{equation}
  \Sqv = \frac{1}{N}\Bigl|\sum_{j=1}^{N} w_j\,\e^{-\iu\qv\cdot\rv_j}\Bigr|^2 ,
  \label{eq:Sq}
\end{equation}
evaluated on the reciprocal lattice $\qv\in(2\pi/L)\mathbb{Z}^d\setminus\{\mathbf{0}\}$ with $w_j=1$ by default.

For a two-phase medium sampled on $N_{\mathrm{pix}}$ pixels or voxels
$\rv_n$ with indicator values $I_n$ and volume fraction $\varphi$, the
spectral density is computed as
\begin{equation}
  \chiVqv = \frac{1}{N_{\mathrm{pix}}}\Bigl|\sum_{n} \bigl(I_n-\varphi\bigr)\,\e^{-\iu\qv\cdot\rv_n}\Bigr|^2
  \prod_{i=1}^{d}\mathrm{sinc}^2\!\Bigl(\frac{q_i\Delta x}{2}\Bigr),
  \label{eq:chiV}
\end{equation}
by fast Fourier transform, where the product is the form factor of a
single pixel or voxel and can be switched off. This is the continuum
spectral density $V^{-1}|\int_V[I(\rv)-\varphi]\e^{-\iu\qv\cdot\rv}\dd\rv|^2$
divided by the pixel volume $\Delta x^d$; ratios such as the
hyperuniformity index below are unaffected. A Tukey window is available
for non-periodic images such as micrographs. Angular averages $\Sq$ and
$\chiVq$ are taken over shells of the reciprocal lattice.

For identical, non-overlapping inclusions of shape $m(\rv)$ centred on the
points of a pattern with number density $\rho$, the two descriptors are
related exactly, in continuum normalisation, by~\cite{torquato2018}
\begin{equation}
  \chiVqv = \rho\,\bigl|\tilde m(\qv)\bigr|^2\,\Sqv ,
  \label{eq:decoration}
\end{equation}
where $\tilde m$ is the Fourier transform of the inclusion. For disks of
radius $a$, $|\tilde m(q)|^2 = (\pi a^2)^2\,[2J_1(qa)/qa]^2$. This relation
makes the point and field representations commensurable. Both sides are in
continuum normalisation, so the field side is Eq.~\ref{eq:chiV} multiplied by
the pixel volume $\Delta x^d$.

\subsection{Hyperuniformity and order}

A structure is hyperuniform when $\Sq\to0$ (points) or $\chiVq\to0$
(fields) as $q\to0$~\cite{torquato2003,zachary2009}. In a finite box, the
limit cannot be taken directly, so \tostada{} fits the small-$q$ part of
the angular average to
\begin{equation}
  X(q) \simeq X_0 + A\,q^{\alpha}, \qquad
  \HU = \frac{X_0}{X(\qpk)} ,
  \label{eq:H}
\end{equation}
with $X$ either $\Sq$ or $\chiVq$, and $X(\qpk)$ the height of the first
dominant peak. $\HU$ thus measures how far the long-wavelength fluctuations
are suppressed relative to the dominant structural feature of the same
structure. It is dimensionless and independent of the normalisation of $X$,
which makes it comparable across representations, and $\HU=0$ is reported
when the fitted $X_0$ falls below the resolution of the measurement, which is
reported alongside it. The exponent classifies hyperuniform media as class~I
($\alpha>1$), II ($\alpha=1$) or III ($0<\alpha<1$)~\cite{torquato2018}.
The full width at half maximum $\Delta q$ of the first peak, divided by $\qpk$, measures how well defined the characteristic length is.

In real space, the number variance $\sigN(R)$ of points in a spherical
window of radius $R$ grows as $R^d$ for a Poisson pattern and more
slowly, as $R^{d-1}$ for class~I, for a hyperuniform one; the
volume-fraction variance $\sigV(R)$ of a field decays as $R^{-d}$ for a typical medium and faster for a hyperuniform one. 

The translational order metric is evaluated from the angular average for both
representations,
\begin{equation}
\begin{gathered}
  \tau = \frac{\Omega_d}{(2\pi D)^d}\int_{q_{\min}}^{q_{\max}} Y(q)^2\,q^{d-1}\,\dd q , \\[2pt]
  Y = \frac{\Sq-1}{\rho}\ \text{(points)},
  \qquad
  Y = \frac{\chiVq}{\varphi(1-\varphi)}\ \text{(fields)}.
\end{gathered}
  \label{eq:tau}
\end{equation}
with $\Omega_d$ the surface of the unit sphere and $D$ a characteristic
length, $\rho^{-1/d}$ for points. For points, $\tau$ measures the deviation of
$\Gtwo$ from an ideal gas and therefore vanishes for a Poisson pattern and
diverges for a crystal in the thermodynamic limit~\cite{torquato2018}. For
fields, $\chiVq$ has no baseline analogous to $\Sq\to1$, so $\tau$ does not
vanish for a disordered medium and compares only between fields of equal
volume fraction and resolution. The cutoffs $q_{\min}$ and $q_{\max}$ are set
by the finite computational domain.

\subsection{Real space and morphology}

The two-point correlation function $\Gtwo(\rv)$ of a point pattern is
computed from a histogram of all pair-difference vectors, normalised so
that an ideal gas gives $\Gtwo=1$, and is direction-resolved; a
differentiable variant is obtained from $\Sqv$ by inverse transform. For
two-phase fields, \tostada{} computes the autocovariance, the spherical
contact distribution $\Hs(\text{r})$ from a single Euclidean distance transform
with edge correction~\cite{torquato2002book}, the lineal-path function
$L(\text{r})$, chord-length distributions along each axis, and percolation
statistics (number of clusters, fraction of the phase in the largest
cluster, spanning along each axis).

Global morphology is captured by the Minkowski functionals: area,
interface length (marching squares) or area (marching cubes), and the
Euler characteristic, computed exactly on the cubical complex or, in
two dimensions, as a density per unit area that is unbiased by the image border~\cite{mecke2000}. For media made of discrete objects or pores, the \code{Morphology} class detects each object, approximates it by a polygon and computes its Minkowski structure metrics $\psi_s$, which quantify local $s$-fold symmetry~\cite{mickel2013}, together with areas, eccentricities, orientations and misorientation angles between neighbours; for bicontinuous media (\code{morphology\_type='bicont'}) it reports the global functionals instead, with percolation and mean chord lengths per axis.
\section{Verification}
\label{sec:verification}

\begin{figure}[!htbp]
  \centering
  \includegraphics[width=\textwidth]{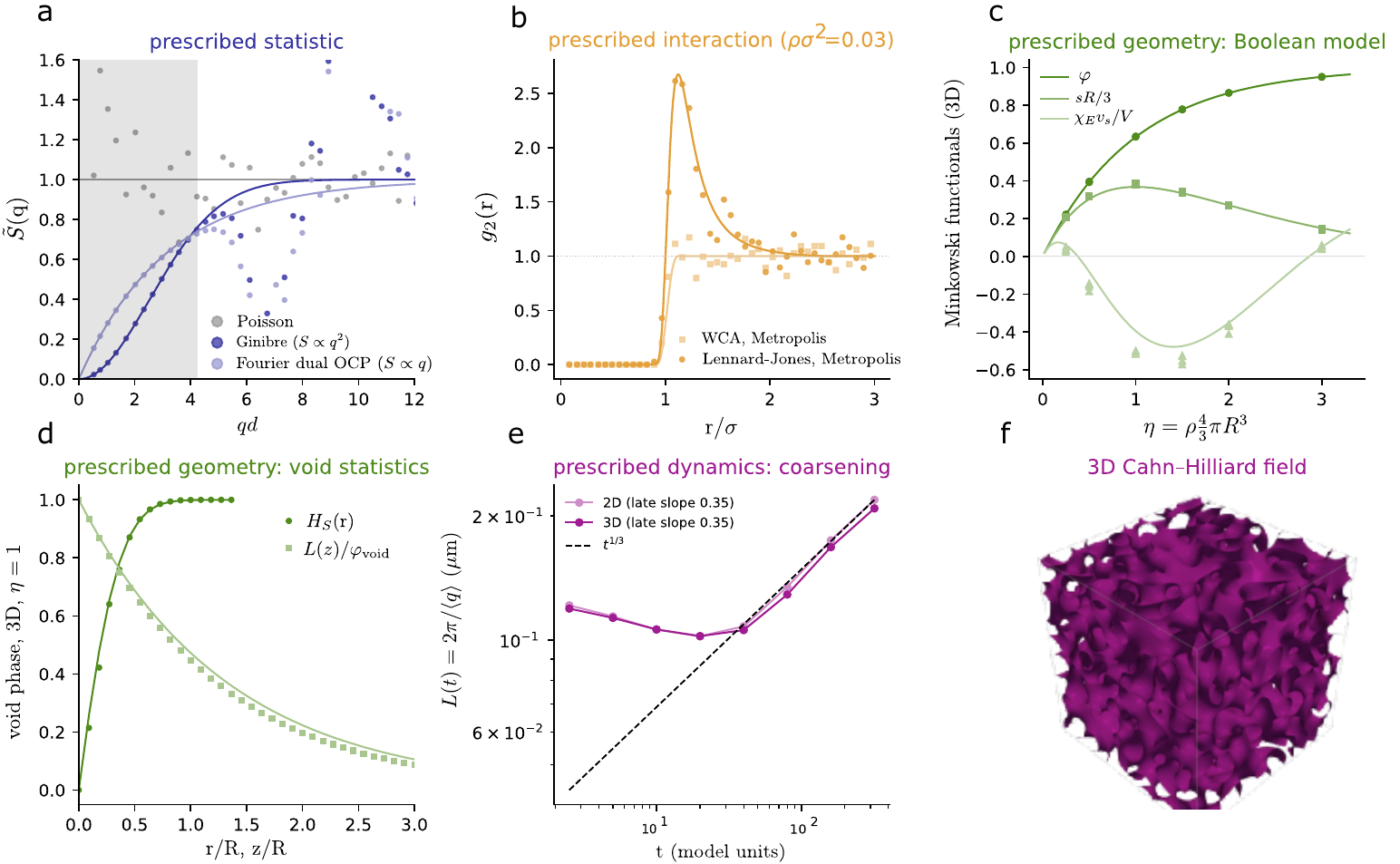}
  \caption{One exact benchmark per generator class. (a)~Prescribed
  statistic: $\Sq$ of point patterns generated to the Ginibre and
  Fourier-dual targets and of a Poisson pattern, against the analytic
  forms (lines); the shaded band marks $\mathcal{K}$. 
  (b)~Prescribed interaction: $\Gtwo(r)$ from Metropolis
  sampling against $\mathrm{e}^{-u(r)/k_BT}$ (lines). (c)~Prescribed
  geometry: volume fraction, surface area and Euler characteristic per
  unit volume of three-dimensional Boolean models against
  Eq.~\ref{eq:boolean}, each normalised to a function of $\eta$ alone.
  (d)~Same model at $\eta=1$: void-phase $\Hs(r)$ and $L(z)$ against
  Eq.~\ref{eq:boolean-void}. (e)~Prescribed dynamics: Cahn--Hilliard domain
  size in two and three dimensions against $t^{1/3}$. (f)~The
  three-dimensional field at the last time.
  Sizes: (a)~$N=400$ points; (b)~20 configurations of about 300 particles;
  (c,d)~$240^3$ voxels, $R\approx11$ voxels, four realisations per $\eta$;
  (e)~$512^2$ and $128^3$ grids of spacing \SI{0.01}{\micro\metre}. }
  \label{fig:verification}
\end{figure}

\Cref{fig:verification} tests each generator class against an exact result.

\paragraph{Prescribed statistic} Point patterns generated to the Ginibre
and Fourier-dual targets of \cref{sec:gen-statistic} reproduce the
analytic $\Sq$ over the constrained region $\mathcal{K}$ (shaded), outside which $\Sq$ is not controlled, and a Poisson pattern scatters about $\Sq=1$. This is shown in \cref{fig:verification}a.

\paragraph{Prescribed interaction} At low density the pair correlation
function of an equilibrium fluid reduces to the Boltzmann factor of the
pair potential~\cite{hansen2013},
\begin{equation}
  \Gtwo(r) = \mathrm{e}^{-u(r)/k_BT}\,\bigl[1+\mathcal{O}(\rho)\bigr].
  \label{eq:g2-lowdensity}
\end{equation}
Metropolis sampling at $\rho\sigma^2=0.03$ reproduces this for a purely
repulsive (Weeks--Chandler--Andersen) and an attractive (Lennard-Jones)
potential, as shown in \cref{fig:verification}b. The latter is the more demanding
test because $\Gtwo$ must exceed unity in the potential well.

\paragraph{Prescribed geometry} For a Boolean model of overlapping
spheres of radius $R$ at number density $\rho$, with
$\eta=\rho\,\tfrac43\pi R^3$, the volume fraction, surface area and Euler
characteristic per unit volume are~\cite{mecke2000}
\begin{equation}
  \varphi = 1-\mathrm{e}^{-\eta},\qquad
  s = 4\pi R^2\rho\,\mathrm{e}^{-\eta},\qquad
  \chi_E/V = \rho\,\mathrm{e}^{-\eta}\Bigl(1-3\eta+\tfrac{3\pi^2}{32}\eta^2\Bigr), 
  \label{eq:boolean}
\end{equation}
and the void phase has the spherical contact distribution and lineal-path
function~\cite{torquato2002book}
\begin{equation}
  \Hs(r) = 1-\mathrm{e}^{-\rho\frac{4}{3}\pi[(R+r)^3-R^3]},\qquad
  L(z) = \mathrm{e}^{-\rho(\frac{4}{3}\pi R^3+\pi R^2 z)} .
  \label{eq:boolean-void}
\end{equation}
Three-dimensional Boolean fields follow Eq.~\ref{eq:boolean} over the whole range of $\eta$, and their void phase at $\eta=1$ follows Eq.~\ref{eq:boolean-void} (\cref{fig:verification}c,d). We attribute the remaining systematic deviations, in $\chi_E/V$ around $\eta\approx1$ and in $L(z)$ at large $z$, to digitising spheres of radius $R\approx11$ voxels, which resolves thin necks and narrow gaps differently from the continuum. 

\paragraph{Prescribed dynamics} After a quench, a conserved order
parameter coarsens with a characteristic length $L(t)\propto t^{1/3}$
(Lifshitz--Slyozov)~\cite{lifshitz1961}. Figure~\ref{fig:verification}e shows the measured $L(t)=2\pi/\langle q\rangle$ from the first moment of $\chiVq$ of
Cahn--Hilliard fields; after an initial transient it approaches $L\propto t^{1/3}$ in both two and three dimensions.

\section{Local symmetry across routes}
\label{sec:structure_metrics}

The Minkowski structure metrics resolve local symmetry cell by cell~\cite{mickel2013}. For a cell with edges of length $l_e$
whose outward normals make angles $\theta_e$ with the $x$ axis,
\begin{equation}
  \psi_s=\frac{\sum_e l_e\,\mathrm{e}^{\mathrm{i}s\theta_e}}{\sum_e l_e},\qquad q_s=|\psi_s| ,
  \label{eq:msm}
\end{equation}
so that $q_s=1$ when all edges follow $s$ equally spaced directions. The
cell average $\langle q_s\rangle$ measures local order; the modulus of the
complex average, $|\langle\psi_s\rangle|$, is large only if the cells also
share one orientation across the sample.

\begin{figure}[!htbp]
  \centering
  \includegraphics[width=1.05\textwidth]{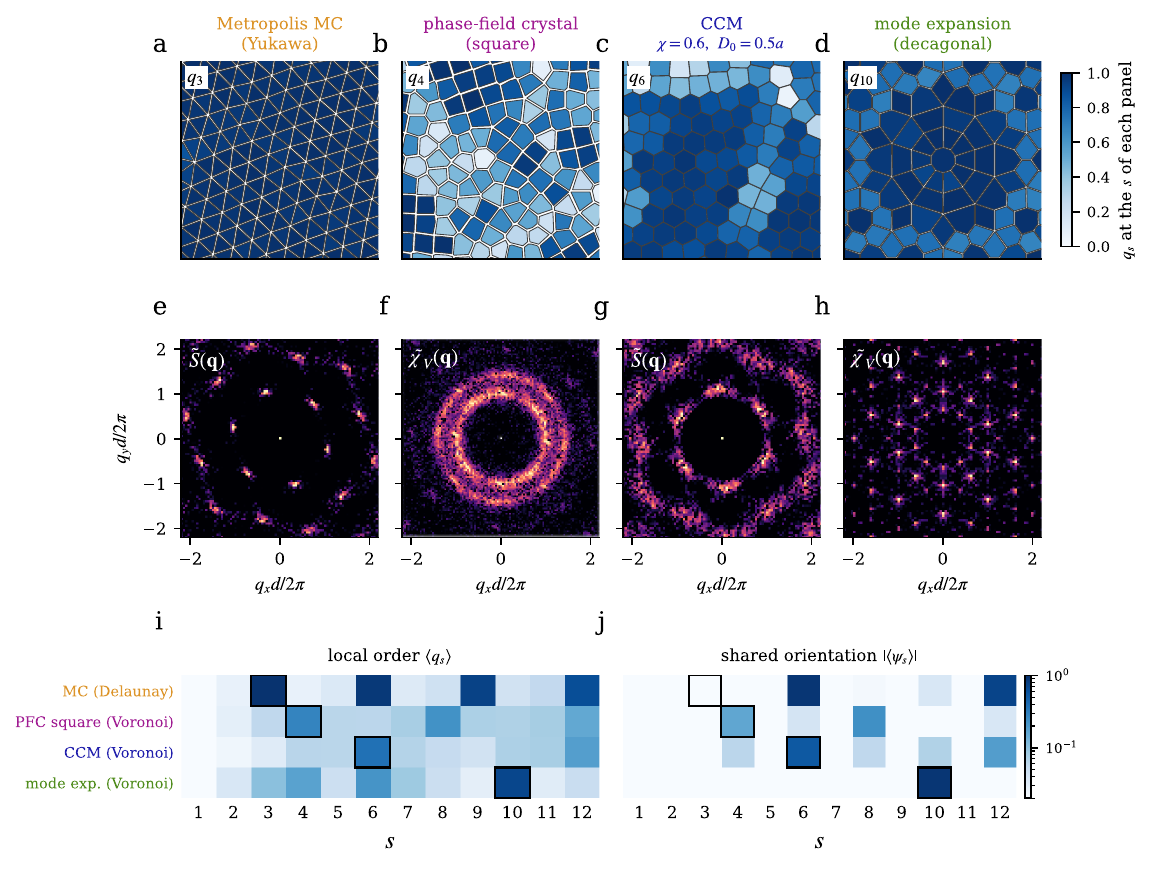}
  \caption{Local symmetry measured the same way for points and fields,
  one structure per generator class (titles coloured as in
  \cref{fig:placeholder}): Metropolis Monte Carlo with a Yukawa potential,
  Delaunay network (interaction); square phase-field crystal (dynamics);
  CCM pattern with $\chi=0.6$ (statistic);
  decagonal mode expansion (geometry). For the fields, the points are
  centroids of the objects above an iso-level. (a--d)~Centre crops, each
  cell coloured by $q_s$ at the $s$ given in the panel. (e--h)~Structure
  factor of the points or spectral density of the thresholded field, $q$
  in units of $2\pi/d$ with $d=\rho^{-1/2}$. (i)~$\langle q_s\rangle$ for
  $s=1\dots12$; boxes mark the symmetry of each structure.
  (j)~$|\langle\psi_s\rangle|$, logarithmic scale.}
  \label{fig:symmetry}
\end{figure}

\Cref{fig:symmetry} applies Eq.~\ref{eq:msm} to one structure per generator
class. Point patterns are tessellated directly, and fields are first reduced
to a point representation, the centroids of the objects that \code{compute\_morphology}
detects above an iso-level.
In both cases the cells of Eq.~\ref{eq:msm} are those of the Voronoi
tessellation of these points, or the triangles of their Delaunay
triangulation, which is what supplies the edges and their normals.
Each structure is marked by its own $s$, because one structure of a different symmetry group was chosen for each generator class so that its intrinsic
$s$-fold symmetry emerges on its own. A
Yukawa system that has crystallised at low temperature is marked by $q_3$ of its Delaunay triangles, a square phase-field crystal by $q_4$, a CCM pattern by $q_6$ and a decagonal mode expansion by $q_{10}$. The CCM pattern 
($\chi=0.6$, $D_0=0.5a$) lies just above $\chi\approx0.5$, where stealthy patterns from collective-coordinate optimisation start to lose their disorder and develop crystalline order~\cite{uche2004}; it was chosen so that local hexagonal order, and with it $q_6$, emerges.

The coherent average separates sample-wide from local order. It is large for the decagonal field and, at $s=6$, for the nearly single-crystalline Monte Carlo pattern, whose up- and down-pointing Delaunay triangles cancel at $s=3$. In contrast, it is small for the polycrystalline fields.

\section{Limitations}
\label{sec:discussion}

The point optimiser is currently developed only for two dimensions. Optimisation is non-convex, so results depend on the initial configuration. 
While the global Minkowski functionals are
computed in two and three dimensions, the polygon-based structure metrics are two-dimensional. The hyperuniformity index depends
on the fitting range and the box size, and $\HU=0$ reports a resolution
limit rather than exact hyperuniformity; the formal tests of the
\code{structure\_factor} toolbox complement it~\cite{hawat2023structurefactor}. 
Finally, the phase-field module is not a general solver, since dedicated frameworks handle far more general equations at
larger scale. Instead, the module exists to place dynamically generated
morphologies in the same representation as everything else.

\section{Conclusion}
\label{sec:conclusion}

Correlated disorder is usually generated and measured within one method
at a time. \tostada{} instead organises generators by what the user
prescribes, a geometric rule, an interaction, a target statistic or a
dynamics, and maps every result onto two shared representations, point
patterns and two-phase fields, measured by one characterisation layer.
Each generator class reproduces a result known exactly, from target
structure factors and the low-density pair correlation to the Minkowski
functionals of three-dimensional Boolean models and Lifshitz--Slyozov
coarsening, so that differences between structures reflect what was
prescribed rather than the code that produced them. 
In other words, specifying and checking a disordered structure through complementary descriptors, in both reciprocal and real space, is itself part of its design.

The next releases carry the same representations beyond structure. Exports of point patterns and fields to electromagnetic and mechanical solvers, including mesh-based ones, will allow design targets to be set on optical or mechanical response rather than on structural statistics alone.
Combined with the characterisation of fabricated samples, the same chain will place designed, simulated and fabricated structures on one footing.
\section*{Code availability}
\tostada{} is open source under the Apache-2.0 licence at
\url{https://github.com/prerakdhawan/TOSTADA}. The version used in this
work, v0.11.0, is archived at Zenodo~\cite{dhawan_2026_25578101}, and installs with
\code{pip install git+https://github.com/prerakdhawan/TOSTADA@v0.11.0}.
The interface may change before version~1.0. Example notebooks in 
\code{examples/} demonstrate 
every workflow used here; the scripts that generate the figures are available from the authors on request. Parts of the code were written and debugged with the suggestions from Claude Opus~5 (Anthropic); the authors have reviewed and tested all of it.                           

\section*{Data availability}
No external data were used. All structures in this work were generated with 
\tostada{}, as described under Code availability.                      

\section*{CRediT authorship contribution statement}
\textbf{Prerak Dhawan:} Conceptualization, Methodology, Software,
Validation, Visualization, Writing -- original draft.

\noindent\textbf{Elias Mende:} Software (documentation, testing), Writing -- review \& editing.

\noindent\textbf{Alexander Sprafke:} Supervision; Writing -- review \& editing.

\section*{Declaration of competing interest}
The authors declare that they have no known competing financial interests
or personal relationships that could have appeared to influence the work
reported in this paper.

\section*{Declaration of generative AI and AI-assisted technologies in the manuscript preparation process}  
During the preparation of this work the authors used Claude Opus~5 (Anthropic)   
in order to draft and edit parts of the text and to check the consistency of      
notation, references and figure captions. After using this tool, the authors reviewed and edited the content as needed and take full responsibility for the content of the published article.                                                 

\section*{Acknowledgements}
Funded by the Deutsche Forschungsgemeinschaft (DFG, German Research Foundation) -- 529736062; 519853330.

\bibliographystyle{elsarticle-num}
\bibliography{refs}

\end{document}